\documentclass[english]{astronomyletters}

\usepackage[hyperfootnotes=false]{hyperref}
\usepackage{babel}
\usepackage{csquotes}
\usepackage[backend=biber,style=numeric,citestyle=authoryear-comp,sorting=nyt,sortcites=false,maxcitenames=2,mincitenames=1,natbib=true,giveninits=true,uniquename=false,uniquelist=false,maxbibnames=6,minbibnames=6,url=false,doi=false,isbn=false,eprint=false]{biblatex}
\usepackage{color}
\usepackage{amsmath}
\usepackage{amsfonts}
\usepackage{amssymb}
\usepackage{epsf}
\usepackage{graphicx}
\usepackage{gensymb}
\usepackage{float}
\usepackage{changes}
\usepackage{adjustbox}
\usepackage{xspace}

\AtEveryBibitem{\ifentrytype{article}{\clearfield{title}}{}}
\DeclareDelimFormat{nameyeardelim}{\addspace}

\makeatletter
\newcommand{\cyrchar}{\@empty}
\makeatother

\newcommand{\code}[1]{\texttt{#1}}
\def\stella{\code{STEL\-LA}\xspace}
\def\levels{\code{LE\-VELS}\xspace}
\def\fatode{\code{FAT\-ODE}\xspace}
\def\wmbasic{\code{Wm-Basic}\xspace}

\DeclareRobustCommand{\sn}[1]{SN~{#1}\xspace}

\newcommand{\WI}[2]{#1_{\mathrm{#2}}}
\def\slantfrac#1#2{ \hspace{3pt}\!^{#1}\!\!\hspace{1pt}/
  \hspace{2pt}\!\!_{#2}\!\hspace{3pt}
} 

\begin{document}

\titles[Modeling Nonequilibrium Kinetics and Spectra of Supernovae]{
  Modeling the Nonequilibrium Kinetics and Spectra of Supernovae:
  The Rosenbrock Method with Solution Positivity Control
}

\authors[Potashov]{
  \nextauth[marat.potashov@gmail.com]{M.~Sh.~Potashov}{1,2,3}
}

\affiliations{
  \nextaffil{Keldysh Institute of Applied Mathematics, Russian Academy of Sciences, Moscow, 125047 Russia}
  \nextaffil{National Research Center ``Kurchatov Institute,'' Moscow, 117218 Russia}
  \nextaffil{Sternberg Astronomical Institute, Moscow State University, Moscow, 119234 Russia}
}

\def\received{Received December 1, 2025; revised December 19, 2025; accepted December 19, 2025}

\def\journame{AUTHOR'S ARXIV VERSION}

\wideabstract{
  Computing the spectra of supernovae at the photospheric phase requires detailed modeling of
  nonequilibrium atomic level populations in a rapidly expanding envelope.
  We consider the fundamental problem of interpreting the observed spectra
  through the solution of a highly stiff system of time-dependent kinetic equations in an expanding envelope,
  where the characteristic time scales of atomic processes differ from the hydrodynamic time scale by many orders of magnitude.
  Based on the analysis of a singularly perturbed system,
  we introduce a heuristic rule for the selective
  deactivation of sparsely populated levels,
  reducing the dimension of the system and the computational cost
  without any loss of accuracy.
  An extremely large scatter of characteristic process time scales
  leads to a numerical instability that manifests itself as nonphysical negative populations
  and a ``jump'' to a false solution.
  We present a modified fourth-order Rosenbrock method
  supplemented by a correction procedure that guarantees
  the positivity of the solutions based on the works of Goldin and Kalitkin.
  This correction acts as a specialized step controller,
  automatically preventing the choice of too large
  integration steps that lead to an instability.
  The method is implemented in the \levels code and has been tested on the type II-P supernova SN~2018aoq.
  We show that the hybrid approach stably integrates a system of more than 1500 equations
  and allows the observed optical spectra to be satisfactorily reproduced,
  making it possible to refine the hydrodynamic explosion parameters
  based on spectroscopic data.
}

\noindent\textit{This author-prepared version differs slightly from the article published in \emph{Astronomy Letters}, Vol.~51, No.~10 (2025), pp.~587--603. The Version of Record is available at \href{https://doi.org/10.1134/S1063773726700015}{doi:10.1134/S1063773726700015}.}


\section{Introduction} \label{sec:intro}

Spectroscopic modeling of supernovae (SNe) is a key tool
for determining the physical conditions,
chemical composition, and kinematics of their ejecta.
At the photospheric phase the radiation is produced in conditions
far from local thermodynamic equilibrium (LTE) and the steady state
\citep{UtrobinChugai2005, PotashovYudin2020},
which requires solving the complete system of kinetic and radiative transfer equations.
A self-consistent calculation of the atomic level populations
including the time-dependent effects is a fundamental problem
for interpreting the observed spectra and testing the hydrodynamic explosion models.

The numerical solution of such problems faces serious computational challenges.
The emerging system of ordinary differential equations (ODEs)
for the level populations is highly stiff:
the characteristic radiative decay time scales (fractions of a second)
differ from the hydrodynamic envelope evolution time scale (days) by many orders of magnitude.
The direct integration by explicit methods is impossible,
while the application of standard implicit high-order schemes,
such as the Rosenbrock methods
\citep{bookHairerWanner1996, bookHairerWanner1999},
often leads to a special kind of numerical instability.
It manifests itself in the emergence of nonphysical negative populations for \emph{large} time steps,
entailing a catastrophic ``jump'' to a false solution
\citep{BelovKalitkin2016, thesisBelov2017}.
The choice of a constantly \emph{small} step undoubtedly solves the problem, but makes
the calculation too laborious.
This problem is particularly acute for systems containing hundreds and thousands of levels of various chemical elements.

Various strategies have been proposed to ensure the positivity of the solutions in stiff chemical kinetics problems:
from simple clipping \citep{Sandu2001}
to using special positivity-preserving schemes
\citep{BlanesEtAl2022, GoldinKalitkin1966, bookPatankar2018, BelovKalitkin2016}.
However, the former, as a rule, leads to the violation of conservation laws and does not solve the jump problem,
while the latter usually have a low order of accuracy.

In highly stiff problems the rounding errors in operations
with sparse matrices caused by the presence of
numerous sparsely populated levels
can change drastically the form of the solution
\citep{KalitkinPoshivaylo2015},
which can lead to ``jumps''.
Therefore, we see another way---a radical reduction of the problem dimension
by discarding the sparsely populated levels within the quasi-steady state methods
\citep{TuranyiEtAl1993}.
However, the blind application of such methods to the kinetics in SN envelopes is risky,
since it can eliminate the levels critically important for the recombination cascades and
the formation of spectral lines.
In general, a careful search for such levels using the computational singular perturbation (CSP) analysis is required
\citep[see][]{MaasPope1992a, MaasPope1992, LamGoussis1994, LuLaw2008, bookKuehn2015, VijayaranganEtAl2024}.

In this paper we present a hybrid approach
that combines an \(L\)-stable fourth-order Rosenbrock method (ROS4)
with a correction procedure that guarantees the positivity of the solutions.
The correction based on the ideas of Goldin and Kalitkin
\citeyearpar{GoldinKalitkin1966}
\citep[see also][]{BelovKalitkin2016, BelovEtAl2017}
is not an independent solver but acts as an intellectual step controller:
its operation signals an unacceptably large integration step,
automatically reducing the step given the error.
This allows a high order of accuracy of the basic method to be preserved by effectively suppressing the instability.
In addition, based on the analysis of a singularly perturbed (CSP) system,
we formulate a heuristic rule for the safe deactivation of some of the sparsely populated levels,
effectively reducing the computational cost without any loss of accuracy in the key components of the solution.

The method is implemented in the \levels code that computes the populations based on the hydrodynamic models obtained by the \stella code.
We demonstrate its operation for the model of the type II-P \sn{2018aoq},
showing a stable integration of a system of more than 1500 levels throughout the photospheric phase after the explosion
and a satisfactory reproduction of the observed optical spectra.

The paper is organized as follows.
First we present a mathematical formulation of the problem
in the form of a system of kinetic equations that are solved together with the radiative transfer equation in lines
in the Sobolev approximation.
Next, we describe in detail: the proposed hybrid numerical method,
the analysis of the problem as a singularly perturbed system, and
the justification of the selective level deactivation rule.
Subsequently, we present the computed spectra for \sn{2018aoq}.
Our main conclusions are summarized in the Conclusions.

\section{Modeling} \label{sec:model}

Let us briefly describe the steps of modeling the processes in an SN envelope.
First the \stella code
\citep{BlinnikovBartunov1993, BlinnikovEtAl1998, BlinnikovEtAl2000, BlinnikovEtAl2006, thesisBlinnikov2000}
computes the response of the gaseous stellar envelope to the released energy
and constructs the evolution of the SN explosion
by solving the system of differential radiation hydrodynamics equations.
In this code the multigroup time-dependent radiative transfer is computed in the moment approximation
in each Lagrangian mass zone
simultaneously with the hydrodynamic, thermodynamic, and energy equations.
The approximation of equilibrium radiation diffusion (radiative heat conductivity) is used in deep layers (core).
The equation of state treats the distribution of populations and the ionization
in the Boltzmann--Saha equilibrium approximation.
The derived hydrodynamic and thermodynamic SN parameters are:
the density profile \(\rho(r,t)\),
the envelope expansion velocity \(v(r,t)\),
the ejecta temperature \(\WI{T}{e}(r,t)\),
the photospheric radius \(R_\mathrm{ph}(t)\), and
the mean continuum radiation intensity \(J_{\nu}(r,t)\)--they are used below at the input into the \levels code
\citep{PotashovEtAl2017, PotashovYudin2020, thesisPotashov2020},
that determines the nonequilibrium level populations
as functions of time \(t\) and distance to the center \(r\) through postprocessing.
For this purpose, the \levels code solves the complete time-dependent
kinetic system of level population equations
together with the line radiative transfer equations in the Sobolev approximation
for each Lagrangian mass zone of the SN envelope.

\subsection{Radiative Transfer in Lines} \label{subsec:model/line}

In \levels the Sobolev approximation
\citep{bookSobolev1947, Castor1970, bookCastor2004, bookMihalas1982, bookHubenyMihalas2014}
is used to compute the mean intensity at the line frequency.
In a static medium a photon of some frequency can be absorbed
in one or more lines close to this frequency
in any part of the stellar envelope.
In moving media, on the contrary, each line is in resonance with the photon
at one specific point along the trajectory.
A large velocity gradient provides a mechanism of escape for the photon,
shifting most of the atoms from the resonance with it.
The applicability criterion for the Sobolev approximation requires that
the change in the physical parameters of the medium be small
in the vicinity of the resonance point.

Our \stella modeling shows that the transition
to homologous (\(v \propto r\) with a high accuracy) envelope expansion,
for example for \sn{1999em}, ends approximately by day 15 after the explosion
\citep{BaklanovEtAl2005, thesisBaklanov2014}.
In Utrobin \citeyearpar{Utrobin2007} for the model of \sn{1999em}
the transition from acceleration to homologous expansion
begins from day 3 after the explosion for the outer zones
and ends on day 11 for the deep regions.
We use the assumption of free homologous ejecta expansion
when applying the Sobolev method
to describe the radiative transfer in lines.
For example, in the classical formulation of the Sobolev approximation,
the local escape probability of photons without scattering \(\beta\) is a fundamental quantity.
For some
Lagrangian mass zone at radius \(r\) and time \(t\),
this quantity is
\begin{equation}\label{eq:beta}
  \beta_{lu}(t,r) = \frac{1 - \exp\,(-\tau_{lu}(t,r))}{\tau_{lu}(t,r)}.
\end{equation}
Here
\begin{equation}\label{eq:taulu}
  \tau_{lu}(t,r) = k_{lu}(t,r)\lambda_{lu}t\,,
\end{equation}
where \(\tau_{lu}\) is the Sobolev optical depth in the \(l {\to} u\) transition,
\(k_{lu}\) is the integrated absorption coefficient,
written as
\begin{equation}\label{eq:klu}
  k_{lu}(t,r) =
  \frac{c^2}{8 \pi} \frac{A_{ul}}{\nu_{lu}^2}\frac{g_u}{g_l}\, \left( n_l(t,r) - \frac{g_l}{g_u}\,n_u(t,r) \right).
\end{equation}
Here \(A_{ul}\) is the Einstein coefficient for the spontaneous \(u {\to} l\) transition,
\(n_l\), \(g_l\), \(n_u\), \(g_u\) are the populations and statistical
weights of the atom at the lower and upper levels, respectively,
the remaining designations are standard.
The radiation intensity in the \(l {\to} u\) transition averaged over the line profile is:
\begin{equation}\label{eq:jlu}
  \begin{aligned}
    J_{lu}(t,r) = (1 - \beta_{lu}(t,r)) &S_{lu}(t,r) +\\
    +& \beta_{lu}(t,r) \, J_c(\nu_{lu},t,r),
  \end{aligned}
\end{equation}
where
\begin{equation}\label{eq:slu}
  S_{lu}(t,r) = \frac{2 h \nu_{lu}^3}{c^2}
  \left( \frac{g_u n_l(t,r)}{g_l n_u(t,r)} - 1 \right)^{-1}
\end{equation}
is the source function,
and \(J_c(\nu_{lu},t,r)\) is the intensity of the surrounding continuum radiation
at the line frequency \(\nu_{lu}\), taken directly from the \stella computations.

Formulas (\ref{eq:beta}), (\ref{eq:jlu}) remain valid
even for the wide L\(\alpha\) line, for which the Sobolev criterion is formally not fulfilled
\citep{Chugai1980a, Grachev1989, HummerRybicki1992}.

The Sobolev approximation needs to be modified
when the continuum absorption is significant.
It is important to take into account Thomson scattering and selective L\(\alpha\) absorption,
whereby the Ca~II ion is ionized from the second level
\citep{Chugai1988b}.
In this case, the destruction of photons in flight and
during scatterings should be taken into account
\citep{HummerRybicki1985, Chugai1987, Grachev1988}.
It is well known
\citep[see][]{HummerStorey1992}
that if for some photon there is a high probability of its destruction during scatterings,
then the number of scatterings experienced is limited and can be very small,
irrespective of how large the optical depth is.
The number of scatterings is also small
if there is a significant probability that the photon is absorbed by a source of continuum opacity in its flight between scatterings.
In this case, there is little chance for the photon to migrate from the line core
(where it has the highest production probability)
to the Lorentz wings (where the natural broadening effects manifest themselves).
In these conditions it is clear that a complete redistribution with Doppler broadening
is a good approximation for all of the resonance and subordinate lines except the first Lyman hydrogen line \(1 \leftrightarrow 2\).
Thus, the escape probability should be calculated
using the Doppler profile for all lines except L\(\alpha\).
For the first resonance hydrogen line
it is necessary to use the Voigt profile
\citep{bookMihalas1982, bookHubenyMihalas2014}
and to take the assumption of a partial redistribution in frequencies as a basis.

Let
\(R_{lu} = {k_c \Delta \nu_D}/{k_{lu}}\)
be the ratio of the continuum absorption coefficient to the mean line absorption coefficient,
where
\(\Delta \nu_D = {\nu_0 v_{th}}/{c}\)
is the thermal Doppler width of the line,
and
\(v_{th} = ({2 k \WI{T}{e}}/{m_\mathrm{H}})^{\slantfrac{1}{2}}\)
is the most probable thermal velocity.
Then, following Chugai \citeyearpar{Chugai1987} and Grachev \citeyearpar{Grachev1988},
we determine \(\beta_{12}^C\)
--- the probability for the loss of an L\(\alpha\) photon in flight when absorbed in continuum:
\begin{equation}\label{eq:beta:continuum:lya}
  \beta_{12}^C = 1.87 \Big(\frac{a}{R_{12}^{3}}\Big)^{\slantfrac{1}{4}},
\end{equation}
where
\(a\) is the Voigt constant
\citep[Eq.~(8.19)]{bookHubenyMihalas2014}.
For other transitions we use the papers of
Hummer and Rybicki \citeyearpar{HummerRybicki1985}
and Puls and Hummer \citeyearpar{PulsHummer1988},
in which the probability \(\beta_{lu}^C\) for the loss of a photon of frequency \(\nu_{lu}\)
when absorbed in continuum is determined from the expression
\begin{equation}\label{eq:beta:continuum}
  \begin{aligned}
    \exp\Big[{-}\left(\frac{\beta_{lu}^C}{2 R_{lu}}\right)^2\Big] &=
    \\
    = \sqrt{\pi}
    \Big[
      R_{lu} +
      \frac{2}{\tau_{lu}}
      &\sqrt{
        {-}\ln\Big(
          \sqrt{\pi}
          \Big[
            R_{lu} + \frac{4}{\tau_{lu}}
          \Big]
        \Big)
      }
    \;\Big].
  \end{aligned}
\end{equation}
Instead of (\ref{eq:beta:continuum})
one can use another approximate expression for
this quantity
\citep[Eq.~(3.31)]{EastmanPinto1993},
but we dwell on expression~(\ref{eq:beta:continuum}).

The total rate of uncompensated radiative transitions
\(u {\rightarrow} l\) is expressed in the form
\(A_{lu} n_u \beta^\mathrm{eff}_{lu}\),
where \(\beta^\mathrm{eff}_{lu}\), following
Chugai \citeyearpar{Chugai1987}, Jerkstrand \citeyearpar{thesisJerkstrand2011}, and Jerkstrand et al. \citeyearpar{JerkstrandEtAl2011, JerkstrandEtAl2012},
we approximately estimate as
\begin{equation}\label{eq:beta:eff1}
  \beta^\mathrm{eff}_{lu} \approx \beta_{lu} + \beta_{lu}^C.
\end{equation}
Thus, substituting \(\beta^\mathrm{eff}_{lu}\) from (\ref{eq:beta:eff1})
for \(\beta_{lu}\) in Eq. (\ref{eq:jlu}),
we additionally take into account the absorption of photons in continuum
in the resonance zone.

A modification of the Sobolev approximation for L\(\alpha\) is also required
due to the selective mechanism of absorption in lines of admixture ions
(for example, there are a large number of Fe~II and Cr~II lines in the vicinity of L\(\alpha\))
and the subsequent photon fragmentation during cascade transitions
\citep{Chugai1988b, Chugai1998}.
To take into account the absorption in admixtures, we can approximately write
\begin{equation}\label{eq:beta:eff2}
  \beta^\mathrm{eff}_{12} \simeq \beta_{12} + \beta_{12}^C + \beta_{12}^L,
\end{equation}
where \(\beta_{12}\) is the Sobolev photon escape probability
(see Eq.~(\ref{eq:beta})),
\(\beta_{12}^C\) is the probability for the loss of the photon when absorbed in continuum,
defined in (\ref{eq:beta:continuum:lya}),
and \(\beta_{12}^L\) is the probability for the loss of the photon in metal lines, respectively.
This definition extends the concept of the effective Sobolev probability
written out previously in Eq.~(\ref{eq:beta:eff1}).

Chugai \citeyearpar{Chugai1988b, Chugai1998} showed that
under conditions typical for SNe~II, the value is \(\beta_{12}^L \sim 4 \times 10^{-9}\).
At the nebular phase for type II-P SNe, the works
\citet{thesisJerkstrand2011, JerkstrandEtAl2012}
estimate \(\beta_{12}^L \approx 10^{-9} - 10^{-8}\).

According to Chugai \citeyearpar{Chugai1988b, Chugai1998},
the probability for the loss of a photon in flight when absorbed
in metal lines is estimated as
\begin{equation}\label{eq:beta:metal}
  \beta^{L}_{12} = \frac{k_z}{k_{12}} \simeq \frac{\sum f_z n_z}{f_{12} n_{1}},
\end{equation}
where \(k_{12}\) is the absorption coefficient in the L\(\alpha\) line,
\(k_z\) is the total absorption coefficient in the metal lines
capable of absorbing L\(\alpha\),
\(f_z\) are the oscillator strengths for these lines,
\(f_{12}\) is the oscillator strength of the \(2\mathrm{p} {\to} 1\mathrm{s}\) transition of the hydrogen atom,
\(n_1\) is the population of the ground hydrogen level,
\(n_z\) is the population of the corresponding metal level.
Here we used Eq.~(\ref{eq:klu}), assuming that
the upper level is populated much less than the lower one.
In the current implementation of \levels we take into account in Eq.~(\ref{eq:beta:metal})
only Fe~II ions and consider only transitions from the lower \(a^4D\) term
with an excitation energy \(\sim\)1~eV.
The energy structure of the Fe~II atom was taken from
the atomic data of the \wmbasic code
\citep{PauldrachEtAl2001}.
The lower \(a^4D\) term is represented by one superlevel with population \(n_{a^4D}\).
We will assume that all Fe~II lines with this lower term
are very close to the center of the Voigt L\(\alpha\) line profile.
In this case, Eq.~(\ref{eq:beta:metal}) is simplified to
\begin{equation}\label{eq:beta:metal:approx}
  \beta^{L}_{12} \simeq \frac{\sum f_{a^4D}}{f_{12}}\frac{n_{a^4D}}{n_{1}}.
\end{equation}
Substituting into (\ref{eq:beta:metal:approx}) the oscillator strengths
from the line list of
Kurucz \citeyearpar{bookSectionKurucz2018}
(on the red side of L\(\alpha\)),
we can estimate \(\sum{f_{a^4D}}/{f_{12}} \approx 0.013\).
Let us calculate the characteristic values of \(\beta_{12}^L\).
If we estimate the iron populations from the
Boltzmann and Saha formulas at an iron mass fraction
\(X_{Fe} \approx 4 \times 10^{-4}\) in the temperature range
\(\WI{T}{e} \approx 3000 - 8000 K\),
then \(\beta_{12}^L \simeq 10^{-9} - 10^{-8}\).
This agrees well with the previous estimates of other authors.
At typical optical depths \(\tau_{12} \sim 10^{10}\)
absorption in metal lines dominates over other channels,
and we have
\begin{equation}\label{eq:beta:eff3}
  \beta^\mathrm{eff}_{12} \simeq \beta_{12}^L.
\end{equation}
However, in the self-consistent calculation
we will use formulas (\ref{eq:beta:eff2}), (\ref{eq:beta:metal:approx}).

\subsection{Kinetic Equations} \label{subsec:model/kinetics}

In the \stella code the entire star is divided into mass zones.
The division in mass coordinate is made nonuniform
and is chosen so as to describe in more detail
the abrupt jumps in density and the transitions between layers
with different chemical composition.
The typical number of zones in computations is from 100 to 300.
Consider one of the above-photosphere homogeneous
Lagrangian mass zones of the envelope.

The total rate of change in the relative population
\(Y_{i,\mathrm{z},k} = n_{i,\mathrm{z},k}/N_{k}\)
of a discrete level \(i\)
for an atom of the \(k\)th element with a degree of ionization \(\mathrm{z}\)
is
\begin{equation}\label{eq:kinetics}
  \frac{DY_{i,\mathrm{z},k}}{D t} = \mathcal{P}_{i,\mathrm{z},k}(t, \mathbf{Y}) - \mathcal{L}_{i,\mathrm{z},k}(t, \mathbf{Y}) = \mathcal{K}_{i,\mathrm{z},k}(t, \mathbf{Y}).
\end{equation}
Here \(n_{i,\mathrm{z},k}\) is the population of level \(i\) of an atom of the \(k\)th element with degree of ionization \(\mathrm{z}\),
\(N_{k}\) is the total number density of atoms of the \(k\)th element.
The functions \(\mathcal{P}_{i,\mathrm{z},k}\) and \(\mathcal{L}_{i,\mathrm{z},k}\)
describe the production and destruction rates for level \(i\)
(\(i = 1,2 \ldots\)),
their explicit form is given in equations (\ref{eq:kinetics:P}--\ref{eq:kinetics:alpha}).
\begin{figure*}[!htbp]
  \centering
  \begin{minipage}{0.95\linewidth}
    \begin{equation}\label{eq:kinetics:P}
      \begin{split}
        \mathcal{P}_{i,\mathrm{z},k}(t, \mathbf{Y})
        & =
        \sum\limits_{u>i} (
          Y_{u,\mathrm{z},k} A_{ui} + Y_{u,\mathrm{z},k} J_{iu} B_{ui}
        )
        +
        \sum\limits_{l<i} Y_{l,\mathrm{z},k} J_{li} B_{li}
        +
        Y_\mathrm{e} N \sum\limits_{l \ne i} Y_{l,\mathrm{z},k} C_{li}
        +
        \\
        & +
        Y_\mathrm{e}N\,\sum\limits_{r}Y_{r,\mathrm{z+1},k}(R_{ri} + Y_\mathrm{e}NC_{ri})
        +
        \sum\limits_{m} Y_{m,\mathrm{z-1},k}\,(P_{mi} + Y_\mathrm{e}NC_{mi})
        \; ,
      \end{split}
    \end{equation}
    \begin{equation}\label{eq:kinetics:L}
      \begin{split}
        \mathcal{L}_{i,\mathrm{z},k}(t, \mathbf{Y})
        & =
        Y_{i,\mathrm{z},k} \alpha_{i,\mathrm{z},k}
        \; ,
      \end{split}
    \end{equation}
    \begin{equation}\label{eq:kinetics:alpha}
      \begin{split}
        \alpha_{i,\mathrm{z},k}(t, \mathbf{Y})
        & =
        \sum\limits_{l<i} (
          A_{il} + J_{li} B_{il}
        )
        +
        \sum\limits_{u>i} J_{iu} B_{iu}
        +
        Y_\mathrm{e} N \sum\limits_{l \ne i} C_{il}
        +
        \\
        &
        +
        \sum\limits_{r}(P_{ir} + Y_\mathrm{e}NC_{ir})
        +
        Y_\mathrm{e}N\sum\limits_{m} (R_{im} + Y_\mathrm{e}NC_{im})
        \; .
      \end{split}
    \end{equation}
  \end{minipage}
\end{figure*}
Here
\(\alpha_{i,\mathrm{z},k}\) is the linear loss coefficient;
index \(r\) is the level number for \((\mathrm{z+1},{k})\);
index \(m\) is the level number for \((\mathrm{z-1},{k})\);
\(Y_{m,\mathrm{z-1},{k}}\) and \(Y_{r,\mathrm{z+1},{k}}\) are the relative populations
of the preceding and succeeding degrees of ionization
of an atom or ion, which are nonzero only if they are possible;
\(Y_\mathrm{e} = n_{e}/N\) is the relative number density of free electrons;
\(n_{e}\) is the absolute number density of free electrons;
\(N\) is the total number density of matter;
\(A_{ui}\), \(B_{ui}\), and \(B_{iu}\) are the Einstein coefficients for spontaneous and induced transitions;
\(C_{li}\), \(C_{il}\) are the collisional transition rates between levels;
\(J_{lu}\) is the radiation intensity in the \(u {\to} l\) transition
averaged over the line profile (\ref{eq:jlu});
\(C_{ir}\), \(C_{mi}\) are the collisional ionization coefficients;
\(C_{ri}\), \(C_{im}\) are the three-body collisional recombination coefficients,
which are related to \(C_{ir}\), \(C_{mi}\) via the Saha factor \(\Phi_{\mathrm{Saha}}(\WI{T}{e})\) as
\(C_{ir} = \Phi_{\mathrm{Saha}}(\WI{T}{e})C_{ri}\);
\(P_{ir}\), \(P_{mi}\) are the photoionization coefficients (\ref{eq:pc});
\(R_{ri}\), \(R_{im}\) are the radiative recombination coefficients
including the induced processes (\ref{eq:rc}).

According to Mihalas
\citeyearpar[Eqs.~(5.66), (5.67)]{bookMihalas1982},
or
\citeyearpar[p.~273]{bookHubenyMihalas2014},
the photoionization coefficient \(P_{ir}\) is the integral
\begin{equation}\label{eq:pc}
  P_{ir}(t) = 4\pi\int\limits_{\nu_{ir}}^{\infty} J_c(\nu, t)\frac{\alpha_{ir}(\nu)}{h\nu}d\nu,
\end{equation}
where \(\nu_{ir}\) is the frequency of the \({i \leftrightarrow r}\) transition,
\(\alpha_{ir}\) is the photoionization cross section for this transition.
For the inverse process the radiative recombination coefficient
\(R_{ri}\) is
\begin{equation}\label{eq:rc}
  \begin{aligned}
    R_{ri}
    &= 4\pi\,\Phi_{\mathrm{Saha}}(\WI{T}{e})\times \\
    &\times\int\limits_{\nu_{ir}}^{\infty} \frac{\alpha_{ir}(\nu)}{h\nu}\left(\frac{2h\nu^3}{c^2} + J_c(\nu, t)\right)e^{-\tfrac{h\nu}{k\WI{T}{e}}}d\nu.
  \end{aligned}
\end{equation}
The coefficients \(P_{mi}\) and \(R_{im}\) are defined similarly.

Under LTE conditions, exact accounting of final states
in photoionization and photorecombination processes is not needed,
since only the total cross sections
\(\alpha^{\text{total}}_{i,z+1} = \sum_r \alpha_{ir}\) enter the detailed balance equations.
In contrast, under non-LTE conditions, it is important to take into account the final states of such transitions,
since each process contributes to the population of various states that are not in equilibrium.
Therefore, in the case when atomic data for detailed cross sections are available for a transition,
we use the partial coefficients (\ref{eq:pc}, \ref{eq:rc}).
When atomic data provide only total cross sections \(\alpha^{\text{total}}_{i,z+1}\),
we proceed differently.
For transitions \(i \leftrightarrow r\) we assume that
\[
  \sum\limits_{r}P_{ir} = P_{ic},
  \quad
  \sum\limits_{r}Y_{r,\mathrm{z+1},k}R_{ri} = R_{ci}\sum\limits_{r}Y_{r,\mathrm{z+1},k},
\]
where \(P_{ic}\) and \(R_{ci}\) are already total coefficients
obtained from (\ref{eq:pc}), (\ref{eq:rc})
where integration is performed for \(\alpha^{\text{total}}_{i,z+1}\),
and the threshold is \(\nu_{ic} = \min_r(\nu_{ir})\).
In practice this holds for most model spectra,
since the rates of bound-bound processes inside an ion are usually much greater than
the photoionization and recombination rates, providing rapid thermalization of high states
\citep{Hillier2023}.
For the channels \(z-1 \leftrightarrow z\)
and \(z \leftrightarrow z+1\)
there is an averaging asymmetry related to the fact that
in the first case we average over initial states (with different thresholds),
and in the second over final states (one threshold).
Therefore, for transitions \(i \leftrightarrow m\) a different approach must be specified.
In this paper we use the approximation of a dominant level \(m_0\) for the ion \(z-1\) (usually the ground one),
reducing the summation over initial states to the contribution of the ground level
\[
  \sum\limits_{m} Y_{m,\mathrm{z-1},k}\,P_{mi} = Y_{m_0,\mathrm{z-1},k}\,P_{m_0},
  \quad
  \sum\limits_{m} R_{im} = R_{im_0},
\]
Integration is performed for \(\alpha_{m_0 i} \approx \alpha^{\text{total}}_{m,z-1}\)
with threshold \(\min_i(\nu_{m_0i})\).
This approach guarantees exact detailed balance in deep layers
where LTE conditions are satisfied.

Separately for hydrogen, the two-photon decay \(2\mathrm{s} {\to} 1\mathrm{s}\) must be taken into account.
To the right-hand side of (\ref{eq:kinetics:P}) for the first hydrogen level,
and for the second level to (\ref{eq:kinetics:L}), one must add
\(A_{2\mathrm{s},1\mathrm{s}}^{2q} Y_{\mathrm{H}^0,2\mathrm{s}}\),
where \(A_{2\mathrm{s},1\mathrm{s}}^{2q}\) is the two-photon decay probability.
In the case when \(l\)-equilibrium is assumed,
\(Y_{\mathrm{H}^0,2\mathrm{s}}=Y_{\mathrm{H}^0,2}/4\) and
\(Y_{\mathrm{H}^0,2\mathrm{p}}=3/4\,Y_{\mathrm{H}^0,2}\),
where \(Y_{\mathrm{H}^0}\) is the relative number density of neutral hydrogen.

The rate of the reverse transition \(1\mathrm{s} {\to} 2\mathrm{s}\)
(two-photon absorption) is much lower than the rate of
\(2\mathrm{s} {\to} 1\mathrm{s}\), and we do not take this process into account.
Indeed, for thermodynamic equilibrium
\(A_{1\mathrm{s},2\mathrm{s}}^{2q} Y^*_{\mathrm{H}^0,1\mathrm{s}} = A_{2\mathrm{s},1\mathrm{s}}^{2q} Y^*_{\mathrm{H}^0,2\mathrm{s}}\),
where the asterisk indicates the equilibrium populations.
Our calculations show that
\(Y_{\mathrm{H}^0,2\mathrm{s}} \gg Y^*_{\mathrm{H}^0,2\mathrm{s}}\),
and \(Y_{\mathrm{H}^0,1\mathrm{s}} < Y^*_{\mathrm{H}^0,1\mathrm{s}}\).
Hence, taking into account that
\(Y_{\mathrm{H}^0,1\mathrm{s}} \gg Y_{\mathrm{H}^0,2\mathrm{s}}\),
it follows that
\[
  A_{1\mathrm{s},2\mathrm{s}}^{2q}{Y_{\mathrm{H}^0,1\mathrm{s}}} =
  A_{2\mathrm{s},1\mathrm{s}}^{2q} \frac{Y^*_{\mathrm{H}^0,2\mathrm{s}}}{Y^*_{\mathrm{H}^0,1\mathrm{s}}}{n_{\mathrm{H}^0,1\mathrm{s}}}
  \ll A_{2\mathrm{s},1\mathrm{s}}^{2q} Y_{\mathrm{H}^0,2\mathrm{s}}.
\]

For the free electron density we use the equation derived from charge conservation:
\begin{equation}\label{eq:kinetics:full:electron}
  \frac{DY_\mathrm{e}}{D t} = \sum\limits_{i,\mathrm{z},k} \mathrm{z}\cdot \mathcal{K}_{i,\mathrm{z},k}(t).
\end{equation}
To avoid numerical drift (accumulation of errors violating conservation laws)
and to preserve the total balance,
we replace in (\ref{eq:kinetics}) the equations for
the level \(p\) with the maximum population among the atoms of the \(k\)th element,
using the particle number conservation law:
\begin{equation}\label{eq:kinetics:full:closure}
  \frac{DY_{p,k}}{Dt} = - \sum\limits_{\mathrm{z},i \ne p} \frac{DY_{i,\mathrm{z},k}}{Dt}.
\end{equation}
The level \(p\) \citep[p.~282]{bookHubenyMihalas2014}
is called the pivot level.

The initial conditions for the populations of all levels and
the electron density for the time-dependent calculation
are calculated in the Saha and Boltzmann approximation,
for each Lagrangian zone at the thermalization depth level,
where LTE conditions are satisfied.
The thermalization depth corresponds to the subphotospheric
regions of the envelope in which the matter temperature coincides with the radiation temperature
and is taken from the \stella modeling.
As the envelope expands, the photosphere moves along the Lagrangian
coordinate toward the stellar center.
The outer boundary of the thermalization region, in which the matter and radiation temperatures are close,
also moves toward the center.
For each specific Lagrangian zone, the time-dependent calculation
begins from the moment of ``escape'' of this zone from the thermalization region.

The atomic data for hydrogen were taken from the results of calculations by the open
software code Flexible Atomic Code
(\code{FAC}\footnote{\url{https://github.com/flexible-atomic-code/fac}})
\citep{Gu2008}.
In the calculation we assume \(l\)-equilibrium,
when at a fixed principal quantum number
\(n\) the populations of fine-structure sublevels
are proportional to their statistical weights,
therefore the data obtained from \code{FAC} are ``folded''
into the so-called
superlevels \citep{HubenyLanz1995, SchweitzerEtAl2000}.
We use a hydrogen model
consisting of 30 levels,
corresponding to the first 30 principal quantum numbers.
The rate of the two-photon decay \(2\mathrm{s} {\to} 1\mathrm{s}\) was taken
from the work of Nussbaumer and Schmutz
\citeyearpar{NussbaumerSchmutz1984}.
Atomic data for the remaining elements were taken from
the \wmbasic software package
\citep{PauldrachEtAl2001, thesisHoffmann2004}.
The partition functions for the Saha equations obtained
from the \wmbasic data agree well with the results
of \cite{BarklemCollet2016}.

The final kinetic system considered in this paper
contains 1566 equations and is described by the following numbers of ionization levels:
H I (30), H II (1), He I (27), He II (14), He III (1), C I (22), C II (36), C III (50),
C IV (27), N I (28), N II (21), N III (40), O I (48), O II (50), O III (50), Ne I (41),
Ne II (50), Ne III (38), Na I (10), Na II (35), Na III (36), Mg I (21), Mg II (26), Mg III (50),
Al I (19), Al II (18), Al III (27), Al IV (50), Si I (21), Si II (40), Si III (50), S I (17),
S II (50), S III (14), Ar I (31), Ar II (16), Ar III (13), Ar IV (11), Ar V (40), Ca I (15),
Ca II (28), Ca III (15), Ca IV (50), Fe I (11), Fe II (50), Fe III (50), Fe IV (45), Ni I (42),
Ni II (50), Ni III (40).

All calculations in this paper were made for the supernova \sn{2018aoq}.
Its hydrodynamic model obtained by the \stella code and the observed spectra of \sn{2018aoq}
are presented in the papers of Tsvetkov et al. \citeyearpar{TsvetkovEtAl2019, TsvetkovEtAl2021}.

%
\begin{figure*}[!t]
  \centering
  \includegraphics[width=0.9\textwidth]{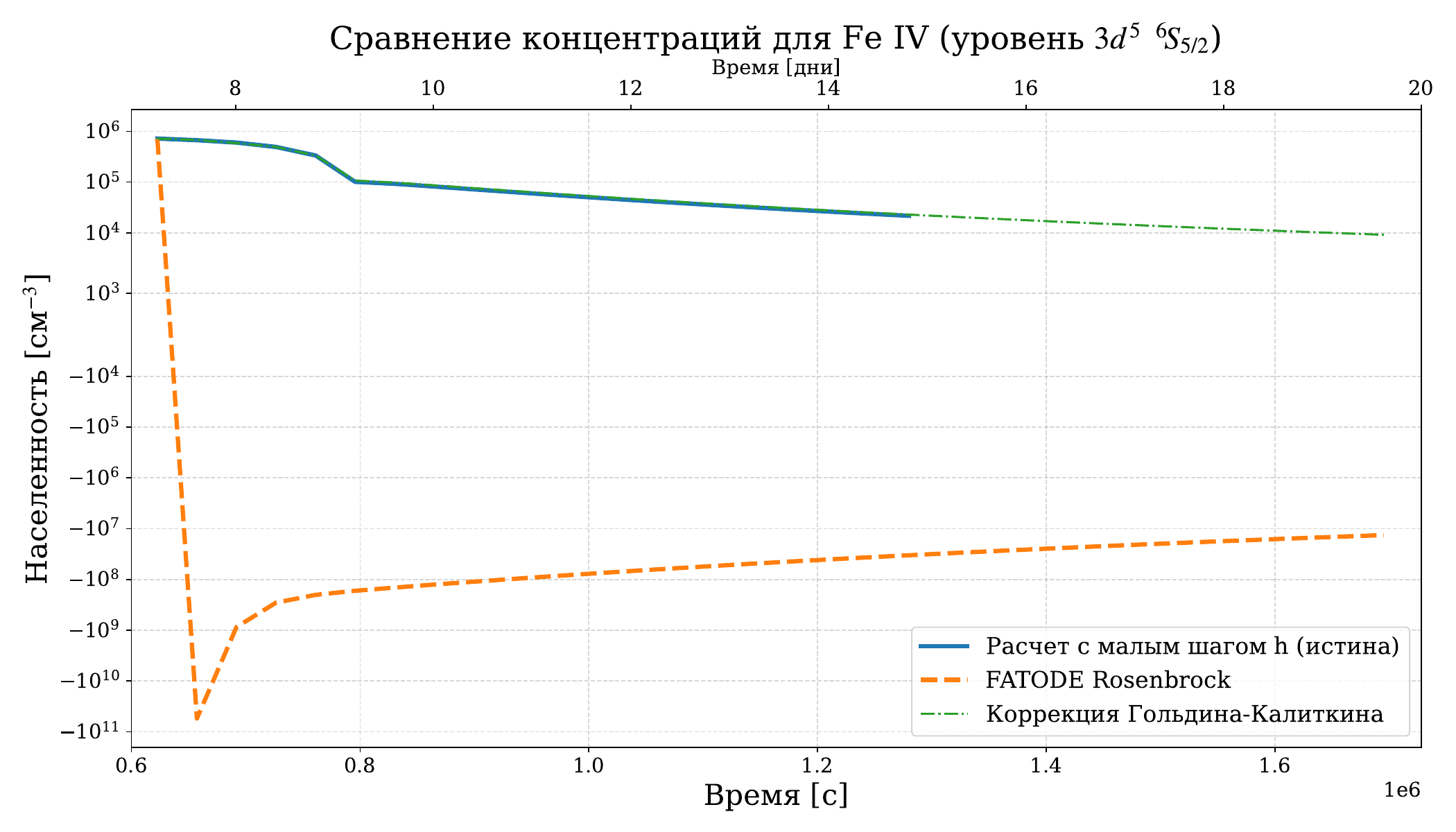}
  \caption{
    Absolute concentration of the ground level of Fe~IV.
    The solid blue line is the calculation with a fixed time step of 1 second.
    The dashed orange line is the calculation with the standard \fatode step controller.
    The dash-dotted green line is the calculation with the standard \fatode step controller
    using the Goldin--Kalitkin correction.
  }
  \label{fig:gkp_correction}
\end{figure*}
\section{Scheme of Calculations} \label{sec:numeric}

\subsection*{The Rosenbrock Scheme with the Goldin--Kalitkin Correction Preserving the Positivity of the Solutions}

The kinetic system (\ref{eq:kinetics}),
describing the behavior of the matter of the envelope of an expanding supernova,
is a stiff system.
The stiffness parameter, introduced as
\begin{equation}\label{eq:stiffness}
  S = \sup\limits_t \frac{\max_i \{|\operatorname{Re}(\lambda_i)|\}}{\min_i \{|\operatorname{Re}(\lambda_i)|\}_{\lambda_i \neq \{0\}}} = \frac{\tau_{\text{slowest}}}{\tau_{\text{fastest}}} \gg 1,
\end{equation}
can reach a value \({\sim 10^{20}}\),
where \(\lambda_i\) are the eigenvalues
of the Jacobian matrix of system (\ref{eq:kinetics}),
and \(\tau \equiv 1/|\lambda|\) are the reciprocal eigenvalues of this matrix
(not to be confused with the wavelength and the optical depth, respectively).
Such a huge spread of characteristic time scales of the processes
occurring in the system is related to the fact that, in addition to fast
atomic decays with small characteristic times,
the system slowly evolves on the hydrodynamic time scale.
For such problems, linearly implicit (explicit--implicit) Rosenbrock methods
\citep{bookHairerWanner1996, bookHairerWanner1999}
are a natural choice due to the combination of
\(L\)-stability \citep{bookKalitkinKoryakin2013},
reliability on stiff systems,
and moderate computational cost per step.

In our calculations we are based on the ROS4 scheme in the \fatode implementation
\citep{ZhangSandu2014}.
This scheme is nonmonotone \citep{GuzhevKalitkin1994},
and in the general case a sawtooth behavior of the solution on a coarse grid is possible.
However, in practice, for system (\ref{eq:kinetics})
negative solutions are also encountered and present a substantially greater danger.
Classical Rosenbrock integrators do not guarantee preservation of positivity
\citep{GoldinKalitkin1966, thesisSchippmann2008, SchippmannBurchard2011, thesisPoshivaylo2014, BelovKalitkin2016, BelovEtAl2017, thesisBelov2017, BlanesEtAl2022}.
The problem is that, despite the uniqueness
of the exact solution of the original differential problem,
the algebraic equations arising at each step of the Rosenbrock method
can converge to a false solution
\citep{BelovKalitkin2016, thesisBelov2017}.
For the ROS4 scheme, convergence
to the correct solution can be achieved by using a finer grid,
i.e., by passing to a substantially smaller time step
\citep{BelovKalitkin2016}.

An illustration of undesirable behavior---
a single fall to a false negative solution---
is shown in Fig.~\ref{fig:gkp_correction}.
Here the population of the ground level of Fe~IV
(full designation in LS-coupling format: \({3d^{5}\;\;{}^{6}\!S_{5/2}}\))
is shown as a function of time.
The calculation with a fixed time step of 1 second is shown by the solid blue curve.
Such a calculation is certainly very resource-intensive
and cannot be used in practice.
The calculation with the standard \fatode step controller
is shown by the dashed orange line.
It is seen how this curve sharply (in one step)
jumps to negative values and never returns
to the correct solution.
For the orange curve, the step was determined by the standard \fatode controller,
which could increase the accepted step size up to 1 hour.

The problem of jumping to a false solution can be solved
by refining the basic Rosenbrock method,
adding the local correction described below,
which strictly ensures positivity of the solution.

Consider the transition from time layer \(s\) to \(s+1\).
After calculating the preliminary solution \(\mathbf{Y^*}\)
by the Rosenbrock method with step size \(h\),
each component is checked for negativity according to
\begin{equation}\label{eq:isnegative}
  Y^*_i < -\max(\varepsilon_{\text{abs}}, \varepsilon_{\text{rel}}|Y^*_i|),
\end{equation}
where \(\varepsilon_{\text{abs}}\) and
\(\varepsilon_{\text{rel}}\) are the
absolute and relative errors of the solver.
We form the vector \(\mathbf{Y^{\text{mix}}}\) as follows:
\(Y_i^{\text{mix}} = Y_i^s\) for all components recognized as negative
in accordance with (\ref{eq:isnegative})
and \(Y_i^{\text{mix}} = Y_i^*\) for all positive components.
For components recognized as negative, the correction is performed by the formula:
\begin{equation}\label{eq:gkp_correction}
  Y_i^{\text{corr}}
  = \frac{
    Y_i^{\text{mix}} +h\, \mathcal{P}_i(\mathbf{Y}^{\text{mix}})
  }{
    1 + h\, \alpha_i(\mathbf{Y}^{\text{mix}})
  },
\end{equation}
where \(\mathcal{P}_i \ge 0\) and \(\alpha_i \ge 0\) are the
total production and linear loss rates of level \(i\),
determined from (\ref{eq:kinetics:P}), (\ref{eq:kinetics:alpha}).
For the remaining components, the final value is taken equal to the preliminary one:
\(Y_i^{\text{corr}} {=} Y^*_i\).

After the local correction, closure is performed
to preserve the specified total concentration of each group of chemical elements.
For each ion of the \(k\)th element subjected to correction, the sum
of concentrations of all its levels and ionization degrees after correction is calculated,
\(\Sigma_k^{\text{corr}} = \sum_{i,z} Y_{i,z,k}^{\text{corr}}\).
Then all level populations of this element are scaled by the constant
\(N_k / \Sigma_k^{\text{corr}}\), where
\(N_{k}\) is the total concentration of atoms of the \(k\)th element specified by the \stella code,
ensuring the normalization condition
\(\sum_{i,z} Y_{i,z,k} = 1\).
The relative concentration of free electrons \(Y_e\)
is recalculated anew from the charge conservation condition.

After forming the physically meaningful approximation
\(\mathbf{Y}^{\text{corr}}\),
a new estimate of the local error \(e_{\text{loc}}\) is calculated for it
\citep[][Eq.~(3.34)]{ZhangSandu2014}.
The step is accepted only if the error of the final
corrected vector \(\mathbf{Y}^{\text{corr}}\)
satisfies the standard Rosenbrock method check
\(e_{\text{loc}} < 1\).
Otherwise, the step is redone for a new value \(h\).
The step controller uses the standard \fatode adaptation formula
\citep{ZhangSandu2014}:
\begin{equation}\label{eq:fatode_step_control}
  h_{s+1} \;=\;
  h_{s} \min \left( \mathcal{F}_{\text{max}}, \max \left( \mathcal{F}_{\text{min}}, \mathcal{F}_{\text{safe}} e_{\text{loc}}^{-1/4} \right) \right),
\end{equation}
where \(\mathcal{F}_{\text{max}}\) is the upper bound of the step increase factor,
\(\mathcal{F}_{\text{min}}\) is the lower bound of the step decrease factor,
and \(\mathcal{F}_{\text{safe}} < 1\) is the safety factor.

The explicit nonconservative one-stage first-order scheme
(\ref{eq:gkp_correction}),
guaranteeing positivity of solutions, was first proposed
in the works of Goldin and Kalitkin \citeyearpar{GoldinKalitkin1966}.
Abroad it is better known as the ``Patankar--Euler scheme''
\citep{bookPatankar2018, thesisSchippmann2008}.
There is a large number of modifications of this scheme
\citep{thesisSchippmann2008, SchippmannBurchard2011, BelovEtAl2017, BlanesEtAl2022},
both of higher order and conservative.
Some of them are used in chemical kinetics
for solving stiff problems \citep{Belov2015, BelovEtAl2017, KimEtAl2020}.
The maximum accuracy of all the above schemes is \(\mathcal{O}(h^2)\).

Let us return to Fig.~\ref{fig:gkp_correction}.
The green dash-dotted line shows the \fatode calculation
with the standard step controller
with the Goldin--Kalitkin correction.
We see that the solution with correction
practically coincides with the reference solution
(solid blue line).

The goal of our modification was to retain the advantages of the
Rosenbrock ROS4 scheme---\(L\)-stability and fourth order of accuracy---
but to add protection against falling into the negative region of the solution.
Since the correction does not coincide with the direction
prescribed by the Rosenbrock scheme and is not a solution of
the linear subproblem specified by the Jacobian matrix,
it formally leads to a local decrease in the order of accuracy.
A rigorous estimate of the local error introduced by it is difficult.
But in practice the proposed \(\mathbf{Y}^{\text{corr}}\)
is accepted by the solver extremely rarely.
In the overwhelming majority of cases, the need
for correction arises only when attempts are made to take too large a step,
and the Rosenbrock method, rejecting such steps, actually prevents its application.
However, the step size
proposed by the controller after rejecting a step with correction
is calculated taking into account the error \(\mathbf{Y}^{\text{corr}}\)
by formula (\ref{eq:fatode_step_control}),
which prevents the solution from falling into the negative region.
Thus, the correction works essentially as a \emph{controller} of the step,
protecting the method from choosing unacceptably large steps
leading to a jump to a false solution.

An important advantage of the proposed correction procedure
is the prevention of
exponential collapse of the integration step,
inevitable in a trigger scheme
in which the step is simply rejected when negative components are detected and then
reduced by a factor
\(\mathcal{F}_{\mathrm{rej}}<1\).
In the trigger strategy, when negativity occurs,
the controller actually receives
infinite error and is forced
to successively reduce the step size \(h_{s+1}^n\) at the \(n\)th iteration
as
\begin{equation}\label{eq:naiv_step_control}
  h_{s+1}^{n} = h_s\;\mathcal{F}_{\mathrm{rej}}^{n},
\end{equation}
which can lead to exponential decrease
and, after a few iterations,
to values comparable to machine precision.
This, in turn, inevitably causes an emergency stop of the solver.
The Goldin--Kalitkin correction avoids such a scenario
by choosing a new step in accordance with (\ref{eq:fatode_step_control}),
which leads to its slow power-law decrease
to a finite value,
as \(h_{s+1} \sim h_s^{-1/4}\;\mathcal{F}_{\mathrm{safe}}\),
since \(e_{\text{loc}}\) depends on \(h_s\) in a power-law manner
(\ref{eq:error_loc}).

\section{Deactivation of Levels} \label{sec:QSS}

Let us ask ourselves the following question: Is it possible to solve the problem of the ``jump''
to a false solution by removing its possible source?
In highly stiff problems, rounding errors in operations
with sparse matrices caused by the presence of
numerous sparsely populated levels
can drastically change the form of the solution
because the problem is ill-conditioned
\citep{KalitkinPoshivaylo2015}.
It is quite possible that the population of the ground Fe~IV level
(Fig.~\ref{fig:gkp_correction}) would not have ``jumped'' to a false solution
if other sparsely populated iron levels had not become slightly negative
several numerical steps earlier because of numerical noise.
Their clipping \citep[see][]{Sandu2001} and the transfer of a small concentration
to the reference level could stabilize the solution by reducing the error
in the LU decomposition.
Reducing the dimension of the system could possibly also rule out
the appearance of false solutions.
However, before this we need to answer the following question:
Is it possible to completely eliminate (deactivate) all sparsely populated levels
from the system of equations?

We will mark as inactive those levels whose population is below the threshold \(Y_{\text{deact}}\).
To preserve the total abundance \(Y_k\) of the \(k\)th element upon level deactivation,
the population of the deactivated level is redistributed to a reference level \(p\):
\(Y_{p,z,k} \leftarrow Y_{p,z,k} + Y_{\text{deact},z,k}\).
The equation for the deactivated level in system (\ref{eq:kinetics}) is replaced by
\({DY_{\text{deact},\mathrm{z},k}}/{D t} = 0\).
The corresponding rows and columns in the sparse Jacobian matrix are also set equal to zero.
Deactivation leads both to a possible reduction in the stiffness of the problem
and to an effective decrease in the system dimension,
allowing the linear equations at each Rosenbrock step to be solved
with smaller errors in the LU decomposition.

However, at each accepted numerical step we should also estimate the possible populations
of the deactivated levels \(Y_{\text{deact}}^*\), as if they remained included in the system.
In accordance with (\ref{eq:kinetics}), for zero derivative we obtain
\[
  Y_{\text{deact}}^* = \mathcal{P_\text{deact}/\alpha_\text{deact}},
\]
If \(Y_{\text{deact}}^* > Y_{\text{react}} > Y_{\text{deact}}\),
then we reactivate the level.
Here it is important to note that the reactivation threshold is higher than the deactivation threshold,
so that there is no ``bounce'' effect--a continuous exclusion and inclusion of the level.
It is usually sufficient to adopt \(Y_{\text{react}} = 10 \cdot Y_{\text{deact}}\).

To check the efficiency and safety of this approach,
it is necessary to analyze the separation of time scales in our system (\ref{eq:kinetics}).

\section{Singularly Perturbed System} \label{sec:csp}

Usually, kinetic systems of the form (\ref{eq:kinetics}) have a partitioned spectrum:
the reciprocal eigenvalues of the Jacobian matrix of the system \(\tau\)
can be ordered as
\begin{equation}\label{eq:fast_slow:tau}
  \tau_{1} < \dots < \tau_{M} \ll \tau_{M+1} < \dots < \tau_{N}.
\end{equation}
Such kinetic systems belong to a class of ODE systems called singularly perturbed ones
\citep{bookKuehn2015},
where the fast and slow dynamics are largely separated into two groups:
\(M\) fast modes and \(N-M\) slow modes.

A fundamental approach to considering such multiple-scale dynamics
is to use an appropriate coordinate transformation
that separates the fast and slow components of the solution.
Thus, we can represent (\ref{eq:kinetics}) as an ODE system
with a small parameter \(\varepsilon\) (\({0 < \varepsilon \ll 1}\))
at the derivatives of the fast variables \(\mathbf{x}_\text{fast}\)
and separate the dynamics into two groups
\begin{equation}\label{eq:fast_slow}
  \begin{aligned}
    \frac{d\mathbf{x}_\text{fast}}{dt} = \varepsilon \frac{d\mathbf{x}_\text{fast}}{d\tau} &= \mathbf{f}(\mathbf{x}_\text{fast}, \mathbf{x}_\text{slow}, \varepsilon),
    \\
    \frac{d\mathbf{x}_\text{slow}}{d\tau} &= \mathbf{g}(\mathbf{x}_\text{fast}, \mathbf{x}_\text{slow}, \varepsilon),
  \end{aligned}
\end{equation}
where \(\mathbf{x}_\text{slow}\) are the slow variables
\citep{bookKuehn2015}.
Here \(\tau\) is the so-called slow time.
The variables \(\mathbf{x}_\text{fast}\) evolve on the time scale \(t\),
whereas the variables \(\mathbf{x}_\text{slow}\) evolve slowly,
on the time scale \(\tau = \varepsilon t\).
If we let \(\varepsilon\) approach zero,
the system of fast variables becomes algebraic.
The solution \({\mathbf{f}(\mathbf{x}_\text{fast},\mathbf{x}_\text{slow},0)=0}\) geometrically
determines a subspace called the critical manifold,
which is the surface where the speed of the fast variables is zero.
However, at a small nonzero \(\varepsilon\) we can construct
a slow, locally invariant manifold (slow invariant manifold, SIM)
by the Fenichel theorem \citep{ZagarisEtAl2003, bookKuehn2015}.
It is a low-dimensional distorted critical manifold
with an important property for our system (\ref{eq:fast_slow}):
any trajectory of the solution of (\ref{eq:fast_slow})
starting outside the SIM relaxes exponentially fast
to this manifold (the fast relaxation phase)
and then evolves slowly on it
\citep{MaasPope1992}.
The SIM is the surface of quasi-steady-state solutions for the fast subsystem,
along which motion continues on slow time scales.
It is invariant because any trajectory starting on it
will remain on the surface of this manifold.
The dynamics of the SIM and the evolution of system (\ref{eq:fast_slow}) along this subspace
are determined by the slow variables.

The original system of kinetic equations (\ref{eq:kinetics}) has the same property.
The CSP (Computational Singular Perturbation) method is well known
in the theory of combustion and chemical kinetics
\citep{LamGoussis1994, MaasPope1992a, MaasPope1992, LuLaw2008, VijayaranganEtAl2024, bookKuehn2015},
and performs a local dynamical change of basis,
transforming the original system (\ref{eq:kinetics})
into a system of equations with separated scales (\ref{eq:fast_slow}).
To separate the scales of the original system (\ref{eq:kinetics}),
let us differentiate (\ref{eq:kinetics}) with respect to time
(in what follows, we omit the level and element indices for brevity):
\[
  \frac{d\mathcal{K}}{dt} = \mathbf{J} \cdot \mathcal{K}, \quad \text{where}
  \quad \mathbf{J} = \frac{d\mathcal{K}}{d\mathbf{Y}}
\]
is the Jacobian matrix of the original system.
Let \(\mathbf{A}\) and \(\mathbf{B} = \mathbf{A}^{-1}\) be matrices
consisting of column and row basis vectors of some new basis.
Then \(\mathcal{K}\) can be represented as a linear combination
of the pure modes \(\mathbf{x}\) of this basis:
\(\mathcal{K} = \mathbf{A} \cdot \mathbf{x}\) or \(\mathbf{x} = \mathbf{B} \cdot \mathcal{K}\).
Hence it follows that
\[
  \frac{d\mathbf{x}}{dt} = \mathbf{\Lambda} \cdot \mathbf{x}, \quad
  \text{where} \quad
  \mathbf{\Lambda} = \left(\frac{d\mathbf{B}}{dt} + \mathbf{B} \cdot \mathbf{J}\right) \cdot \mathbf{A}.
\]
Ideally, the equations for various modes should not be coupled
and can be solved independently if \(\mathbf{\Lambda}\) is a diagonal matrix.
For linear autonomous systems, this is achieved by a spectral decomposition
of the Jacobian matrix with a simple spectrum (all eigenvalues are different).
Then the eigenvalues of \(\mathbf{J}\) lie on the diagonal of \(\mathbf{\Lambda}\),
while \(\mathbf{A}\) and \(\mathbf{B}\) are composed of the eigenvectors of \(\mathbf{J}\).
In the general nonautonomous case for nonlinear systems,
the basis vectors rotate with time, and it is difficult to diagonalize \(\mathbf{J}\).
In such cases, the CSP refinement procedure \citep{LamGoussis1994}
can be used to iteratively search for the pair \(\mathbf{A}\) and \(\mathbf{B}\).
Such algorithms have been independently proposed in various fields of science
\citep{Wu1980, conferencePaperZhuJohnson1990, VanDerKloetNeerhoff2000, conferencePaperNeerhoffVanDerKloet2001, thesisKuijstermans2003, bookBoyceDiPrima2012, PotashovYudin2020, thesisPotashov2020}.

%
\begin{figure*}[!t]
  \centering
  \includegraphics[width=0.9\textwidth]{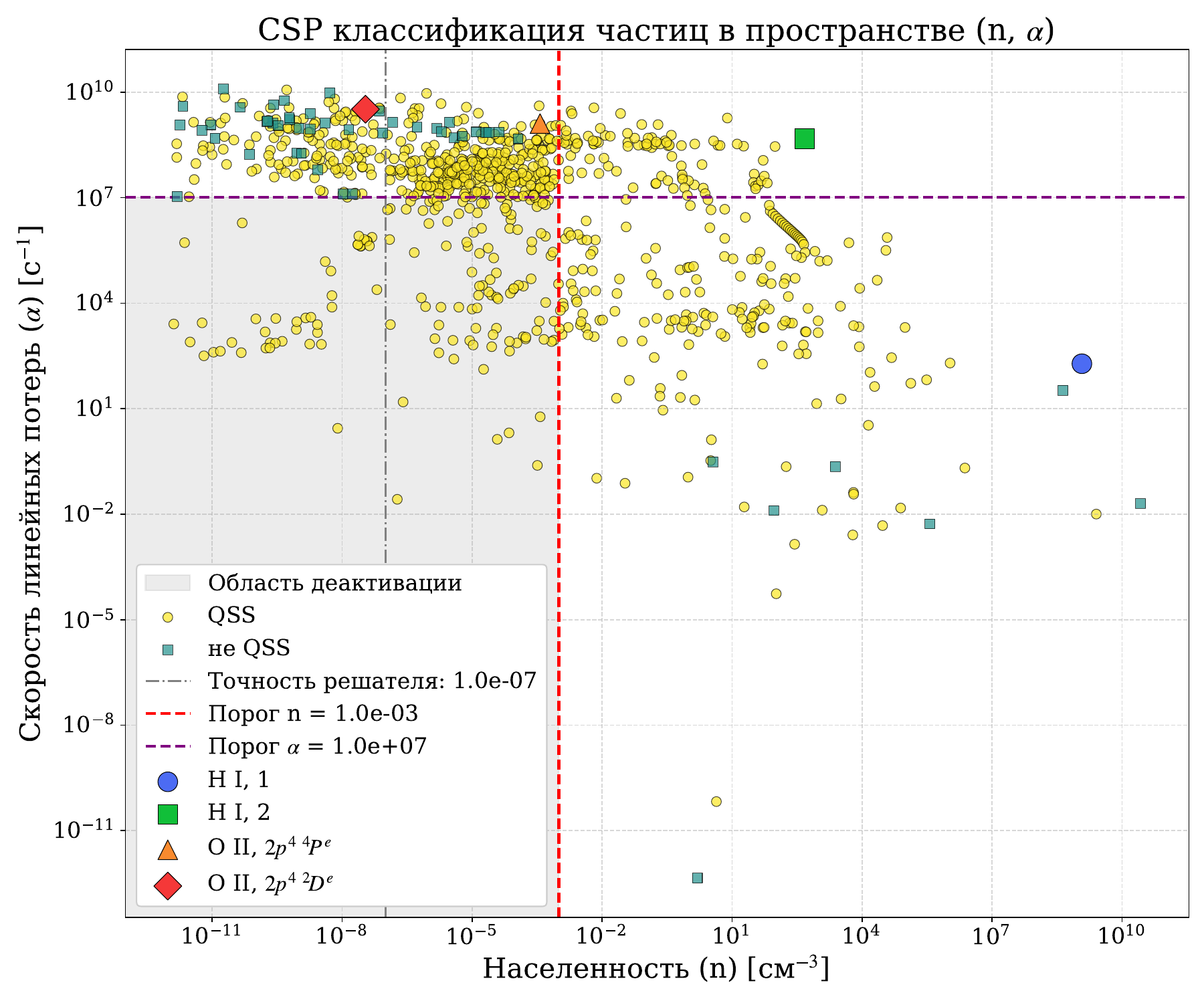}
  \caption{
    CSP (Computational Singular Perturbation) classification of levels
    of one of the above-photosphere zones
    of \sn{2018aoq} on day 17 after the explosion.
    Quasi-steady-state (QSS) levels are marked by yellow circles,
    nonstationary ones by blue squares.
    Details in the text.
  }
  \label{fig:csp_scatter_analysis_alpha}
\end{figure*}
\begin{figure*}[!t]
  \centering
  \includegraphics[width=0.9\textwidth]{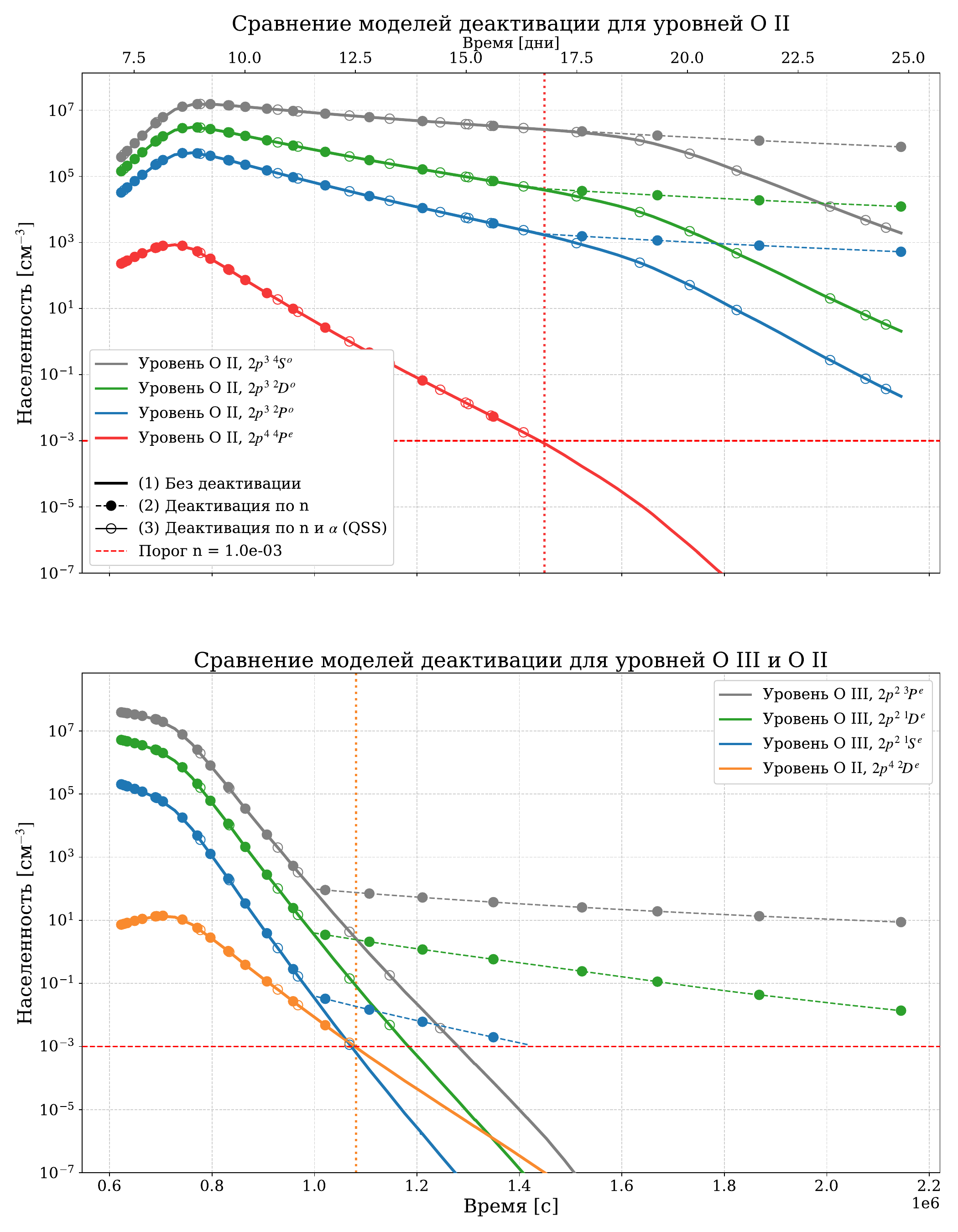}
  \caption{
    Effect of deactivation of high-energy oxygen levels O II
    \({2p^{4}\;{}^{4}\!P^{e}}\) and \({2p^{4}\;{}^{2}\!D^{e}}\)
    on the behavior of three low-energy
    levels of O II (upper panel) and O III (lower panel).
    The modes without deactivation,
    deactivation of all sparsely populated levels,
    and deactivation of sparsely populated levels with small linear loss rates \(\alpha\) are compared.
  }
  \label{fig:deactivation_comparison}
\end{figure*}
\begin{figure*}[!t]
  \centering
  \includegraphics[width=0.9\textwidth]{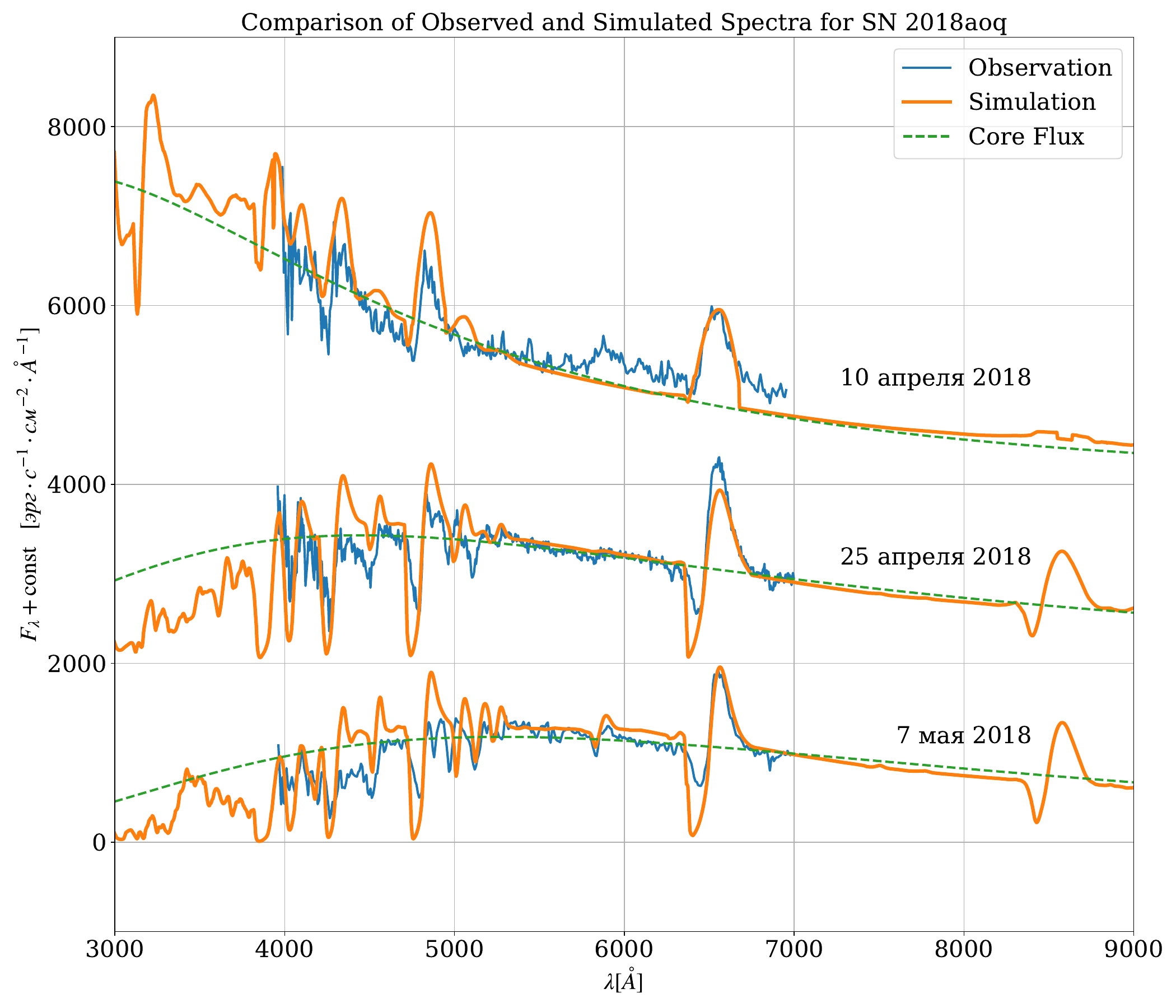}
  \caption{
    Comparison of observed spectra from
    \cite{TsvetkovEtAl2019}
    on days 11, 26, and 38 after the explosion (thin blue curve)
    with calculated ones (thick orange curve)
    using \levels based on the
    \stella model \citep{TsvetkovEtAl2021}.
    The dashed green curve is the flux from the photospheric core in the \stella model.
  }
  \label{fig:spectrum_sn2018aoq_comparison}
\end{figure*}

The result of the procedure allows one to obtain a block-diagonal matrix \(\mathbf{\Lambda}\), which is split
into \(N-M\) slow \(\mathbf{\Lambda}_{\text{slow}}\) and \(M\) fast components \(\mathbf{\Lambda}_{\text{fast}}\):
\begin{equation}\label{eq:kinetics:csp}
  \begin{aligned}
    \frac{d\mathbf{x}_{\text{fast}}}{dt} &= \mathbf{\Lambda}_{\text{fast}}\mathbf{x}_{\text{fast}}, \quad
    \frac{d\mathbf{x}_{\text{slow}}}{dt} = \mathbf{\Lambda}_{\text{slow}}\mathbf{x}_{\text{slow}}, \\
    \mathbf{\Lambda} &=
    \begin{pmatrix} \mathbf{\Lambda}_{\text{fast}} & 0 \\ 0 & \mathbf{\Lambda}_{\text{slow}}
    \end{pmatrix}, \\
    \mathbf{A} &= (\mathbf{A}_{\text{fast}} \quad \mathbf{A}_{\text{slow}}), \quad
    \mathbf{B} =
    \begin{pmatrix} \mathbf{B}_{\text{fast}} \\ \mathbf{B}_{\text{slow}}
    \end{pmatrix}, \\
    \mathbf{\Lambda}_{\text{fast}} &= \left(\frac{d\mathbf{B}_{\text{fast}}}{dt} + \mathbf{B}_{\text{fast}} \cdot \mathbf{J}\right) \cdot \mathbf{A}_{\text{fast}}, \\
    \mathbf{\Lambda}_{\text{slow}} &= \left(\frac{d\mathbf{B}_{\text{slow}}}{dt} + \mathbf{B}_{\text{slow}} \cdot \mathbf{J}\right) \cdot \mathbf{A}_{\text{slow}}.
  \end{aligned}
\end{equation}
In the last system, equations for different modes are already completely separated and can be solved independently.
All eigenvalues of the matrices \(\mathbf{\Lambda}\) inherit the property of the eigenvalues of \(\mathbf{J}\)
and are divided into two groups---
the real parts of \(M\) eigenvalues of \(\mathbf{\Lambda}_\text{fast}\) are negative and have large absolute values
compared with the second group of \(N-M\) small eigenvalues of \(\mathbf{\Lambda}_\text{slow}\) of order \(\mathcal{O}(1)\).
Introducing finally \(\varepsilon = \tau(M)/\tau(M+1) \ll 1\)
and passing to the slow time \(\varepsilon t\),
we obtain that system (\ref{eq:kinetics:csp})
is indeed described by singularly perturbed equations (\ref{eq:fast_slow}).
This means that the original system, represented in form (\ref{eq:kinetics:csp}), shows the same properties:
\(M\) fast modes \(\mathbf{x}_{\text{fast}}\), forming the fast subspace,
relax exponentially fast onto SIM of dimension \(N-M\),
whose dynamics are mainly determined by the slow \(\mathbf{x}_{\text{slow}}\).
Such relaxation onto SIM is a manifestation of the dissipativity property,
when solutions are compressed into a ``tube'' along the time axis
\citep{PotashovYudin2020, thesisPotashov2020}.

After the fast and slow subspaces are separated, the \(i\)th physical level is considered a good
quasi-steady-state candidate (Quasi Steady-State, QSS)
if it satisfies the condition \citep{LuLaw2008}:
\begin{equation}\label{eq:qss}
  |Q_i| < \delta.
\end{equation}
Here \(\mathbf{Q} = \text{diag}(\mathbf{A}_{\text{slow}}\mathbf{B}_{\text{slow}})\) is
a diagonal matrix consisting of the elements of the projection matrix onto the SIM.
\(Q_i\) points to a correlation of the \(i\)th level with the SIM.
Thus, if \(|Q_i|\) is negligible (less than some small threshold value \(\delta \ll 1\)),
the \(i\)th level predominantly belongs to the fast subspace orthogonal to the slow one.
The amplitude of the fast modes decays exponentially fast after the relaxation process,
or is said to be ``exhausted,'' corresponding to the loss of degrees of freedom by the trajectory.
Being exhausted, these levels ``live'' on the SIM but do not determine its evolution.
The behavior of these levels can be approximated by the quasi-steady state,
since \(\delta\) limits the relative error in their population.

The remaining levels either can completely belong to the SIM,
with their trajectories located in this manifold,
or can be intermediate levels with \({|Q_i| = \mathcal{O}(1)}\).
The intermediate levels are also exhausted exponentially fast and end up on the SIM
on the fast time scale, but at the same time they have a fairly large projection onto this manifold.
The levels that do not satisfy condition (\ref{eq:qss}) determine the evolution of the SIM
on the slow time scale.

Since the system is time-dependent and the local spectrum of the Jacobian matrix
continuously changes due to the evolution of physical parameters
(temperature, density, continuum radiation intensity, etc.),
while the dimension of the SIM changes, a level can switch between QSS and non-QSS.
The accuracy of this switch depends on \(\delta\) (\ref{eq:qss}).
If we remove condition (\ref{eq:qss}), the entire system can be assumed to be in the steady state.
As \(\delta\) decreases, other parameters being equal,
the number of true QSS levels decreases, and levels with a significant projection
onto the fast subspace and a large nonzero projection onto the SIM appear.
The equations for these levels can no longer be considered steady-state ones,
since changes in their populations on long time scales on the SIM surface
will affect the dynamics of the entire system.
We call such levels time-dependent.

For the CSP method to operate, it is necessary to specify the time boundary
of the separation in (\ref{eq:fast_slow:tau}) between the slow and fast processes.
When solving a system with a partitioned spectrum
\(|\lambda_1| \ge \dots \ge |\lambda_M| \gg |\lambda_{M+1}| \ge \dots \ge |\lambda_n|\)
by the Rosenbrock method, the stability is determined by the fast modes,
while the local integration error is determined mainly by the slow modes
(\(|\lambda_i| \sim \mathcal{O}(1)\), \(i \geq M+1\)).
For the \(L\)-stable ROS4 method, the fast modes are suppressed even for large steps \(h\).
To ensure the required accuracy \(\mathit{tol}\),
we choose the solver step based on the order of the method \(p\).
The local error for a method of order \(p\) is
\begin{equation}\label{eq:error_loc}
  e_{\text{loc}} \sim |(h\lambda_{M+1})^{p+1}| \lesssim tol
\end{equation}
\citep{bookHairerWanner1996, bookHairerWanner1999}.
Thus, the optimal step for ROS4 \((p = 4)\), determined by the accuracy of integrating the slow modes,
is, in order of magnitude,
\[
  h \sim \frac{\mathit{tol}^{1/5}}{|\lambda_{M+1}|}.
\]
This allows us to use the value of the last successful integration step \(h\)
as a practical estimate of the boundary time scale \(\tau_M = 1/|\lambda_{M}|\)
that separates the fast and slow processes
\(\tau_{M} \ll h \lesssim \tau_{M+1}\).
Implicit methods differ favorably from explicit ones precisely
by allowing a large step that is not limited by the fastest processes of the system;
for explicit methods, the solver step is determined by the scale of the fastest process \(\tau_1\).

Our goal here is not to apply the full CSP procedure,
but only to use this analysis to search for QSS levels
and to assess the possibility of deactivating sparsely populated levels
in our system (\ref{eq:kinetics}).
Figure~\ref{fig:csp_scatter_analysis_alpha} presents a level diagram of system (\ref{eq:kinetics})
for one of the above-photosphere mass zones on day 17 after the explosion
for the \sn{2018aoq} model.
As a separator of the slow and fast processes, we took the size of the last successful Rosenbrock step.
Our computation was performed without deactivation.
As an illustration, we present our analysis at \(\delta \approx 0.03\);
the QSS and time-dependent levels are indicated by the yellow circles and cyan squares, respectively.
The absolute populations of the levels and their linear loss rates (\ref{eq:kinetics:alpha})
are shown along the axes of the diagram.
The marked H I and O II levels (diamond, triangle, square, and circle) are time-dependent.
The importance of taking into account the time-dependence effect in SN envelopes
for hydrogen atomic levels was considered in the following papers:
\cite{UtrobinChugai2005, FranssonKozma1993, DessartHillier2007,
PotashovEtAl2017, PotashovBlinnikov2019, PotashovYudin2020, thesisPotashov2020}.

As the SN envelope cools and expands, all points on the diagram
slowly migrate leftward to lower populations.
On the way, some levels can pass from time-dependent to QSS,
while other levels can pass backward.
The sparsely populated levels O II \({2p^{4}\;{}^{4}\!P^{e}}\) and O II \({2p^{4}\;{}^{2}\!D^{e}}\),
which remained time-dependent on the way of crossing the deactivation threshold in population
(the red vertical dashed line), are marked in Fig.~\ref{fig:csp_scatter_analysis_alpha}.
Let us show that their deactivation introduces a significant error
into the population distribution of the system.

Figure~\ref{fig:deactivation_comparison} presents our computations in regime (1)
without deactivation (solid lines) and regime (2) with deactivation
of all sparsely populated levels (dashed lines with filled marker circles).
On the upper panel, we see that at the time of deactivation of the O II level
\({2p^{4}\;{}^{4}\!P^{e}}\) (marked by the vertical dotted red line),
all solutions for the other O II levels in regime (2)
deviated significantly from the true curves of regime (1).
At the same time, on the lower panel, we see that deactivation of the O II level
\({2p^{4}\;{}^{2}\!D^{e}}\) (marked by the vertical dotted orange line)
violated the behavior of three low-energy, highly populated levels of O III.
This observation shows that eliminating all sparsely populated levels from the system
can lead to incorrect solutions.

The CSP analysis is extremely resource-demanding,
and it is basically impossible to use it as a working tool to search for QSS levels
at every computational step (or once in several steps) for our problems.
However, we can propose a corrected deactivation/reactivation mechanism.
It can be seen from Fig.~\ref{fig:csp_scatter_analysis_alpha} that,
among sparsely populated levels, the majority of time-dependent levels
are concentrated in the region of large linear loss rates \(\alpha\).
Usually, the high-energy levels with very large radiative rate coefficients
involved in recombination cascades are such time-dependent levels.
Metastable levels (irrespective of \(\alpha\)) may also belong
to the sparsely populated time-dependent levels, but their number per ion is comparatively small.
Therefore, the bulk of the sparsely populated time-dependent levels
indeed lies in the upper left quadrant of the diagram: small \(n\) and large \(\alpha\).
The boundary of slow \(\alpha\) can be chosen through a preliminary offline CSP analysis
(the horizontal violet dashed line in Fig.~\ref{fig:csp_scatter_analysis_alpha}).
It can be seen from Fig.~\ref{fig:deactivation_comparison} that the behavior of the oxygen levels
coincides with the true one (solid lines) only if we deactivate the levels
in accordance with the heuristic rule--the most sparsely populated ones
with low linear loss rates (dashed lines with open marker circles),
corresponding to the gray zone in Fig.~\ref{fig:csp_scatter_analysis_alpha}.

Thus, the hypothesis that numerical instability can be suppressed
through the deactivation of all sparsely populated levels proved untenable.
Our CSP analysis showed that time-dependent levels (predominantly with large \(\alpha\))
are encountered among them, and their elimination distorts the dynamics of the system.
However, the heuristic rule that allows one to deactivate only levels with small \(\alpha\)
(i.e., slow ones and, as a rule, weakly affecting the overall dynamics)
proved operational.
Such selective deactivation reduces the dimension of the system,
the computational cost, and the level of numerical noise.
For example, a large number of sparsely populated levels with small \(\alpha\)
in the Jacobi matrix are not diagonally dominant.
Their deactivation allows the LU decomposition to be made with smaller errors.
However, it is important to note that the careful choice of numerical steps
made using the Goldin--Kalitkin correction remains a direct and guaranteed protection
from a jump to a nonphysical negative solution.


\begingroup
\renewcommand{\MakeUppercase}[1]{#1}
\section{SPECTRA OF \sn{2018aoq}} \label{sec:spectra}
\endgroup

Figure~\ref{fig:spectrum_sn2018aoq_comparison} presents the final computed spectra
of the type II-P supernova \sn{2018aoq} in NGC 4151 based on the \stella model
presented in Tsvetkov et al. \citeyearpar{TsvetkovEtAl2021}.
The spectra obtained through the \levels solution of the complete kinetic system
(\ref{eq:kinetics}) using the Goldin--Kalitkin correction and level deactivation
are represented by the thick orange lines.
In contrast, the observed spectra (thin blue lines) were obtained with the 2-m telescope
at the Shemakha Astrophysical Observatory and correspond to 11, 26, and 38 days
after the explosion \citep{TsvetkovEtAl2019}.
The green dashed lines indicate the continuum photospheric core flux computed by the \stella code.
The emergent flux in this code is computed by closing the moment equations at the outer boundary
by the Eddington factor and the subsequent transformation of the spectral energy density
to the observer's rest frame using the correction factors derived from a detailed solution
of the transfer equations along the characteristics, taking into account the Doppler effect
and aberration \citep{thesisBlinnikov2000}.
The spectrum of the emergent continuum radiation in the \stella code is computed within LTE.
The contribution of millions of lines taken into account in this computation
is averaged within each of the \(\sim\)100 frequency groups through the expansion opacity method
\citep[see][]{EastmanPinto1993, FriendCastor1983, PotashovEtAl2021a},
because of which the individual lines are ``smeared'' into a smooth continuum.

The thick orange lines in Fig.~\ref{fig:spectrum_sn2018aoq_comparison}
correspond to the spectra computed with \levels.
These spectra are constructed in the Sobolev approximation by integrating the emitted flux
for a given frequency over the surface of equal radial velocities
\citep{bookMihalas1982, bookHubenyMihalas2014}.
Thus, the line radiation at a specific frequency is assumed to be emitted
by the corresponding surface.
In this case, the shielding of this surface by other surfaces corresponding
to the long-wavelength multiple components, the so-called CD-surfaces,
\cite[from Common Direction,][]
{RybickiHummer1978, Olson1982, Andronova1990}, is taken into account.
The flux at frequency \(\nu\) is expressed by the formula
\begin{equation}
  \begin{split}
    \frac{F_\nu}{2 \pi r_{ph}^2} &= \sum_{\nu_{ik}}
    \int \limits_0^{\infty} S_{ik}(r_d) (1 - \exp(-\tau_{ik}(r_d, \mu_d))) \times
    \\
    &\times \exp\left(-\sum_{\nu_{jl} < \nu_{ik}} \tau_{jl}(r_e, \mu_e)\right) p dp +
    \\
    &+ I_c(\nu, r_{ph}) \int \limits_0^1 \exp\left(-\sum_{\nu_{ik}} \tau_{ik}(r_d, \mu_d)\right) p dp,
  \end{split}
\end{equation}
where \(I_c(\nu, r_{ph})\) is the continuum intensity of the outgoing radiation
at frequency \(\nu\) from the photosphere surface of radius \(r_{ph}\), calculated by \stella,
\(v(r_{ph})\) is the envelope velocity at the photosphere level,
\(\tau_{ik}(r_d, \mu_d)\) is the Sobolev optical depth of the line of transition \(i \to k\)
(see formula~\ref{eq:taulu}),
at the spatial point \(r_d\), \(\mu_d\) is the cosine of the angle between the radius vector and the line of sight,
\(p\) is the dimensionless impact parameter, and
\(z\) is the dimensionless distance along the line of sight.
The positions of the surface of equal radial velocities \((r_d, \mu_d)\)
and CD surfaces \((r_e, \mu_e)\)
are determined from the following conditions:
\(r_d \mu_d = \frac{c(\nu - \nu_{ik})}{\nu_{ik} v(r_{ph})}\),
\(r_e \mu_e = \frac{c(\nu - \nu_{jl})}{\nu_{jl} v(r_{ph})}\),
\(r_d \sqrt{1 - \mu_d^2} = r_e \sqrt{1 - \mu_e^2} = p\).
All spatial quantities \(p\), \(z\), \(r_d\), and \(r_e\) are normalized to the photosphere radius \(r_{ph}\).
The green dashed lines correspond to fluxes \(\pi r_{ph}^2 I_c\).

Comparing the \levels spectra with observations in the future opens up new opportunities
to correct the \stella models, which were previously determined mainly by the light curves
in various frequency bands.

\section{Conclusions} \label{sec:conclusion}

In this paper we considered the problem of numerically modeling the nonequilibrium kinetics
of atomic levels in an expanding SN II-P envelope.
The resulting ODE system is highly stiff, leading to a characteristic numerical error:
when using standard implicit high-order schemes, such as the Rosenbrock method,
the solution can acquire nonphysical negative populations and can catastrophically ``jump''
to a false solution
\citep{BelovKalitkin2016, thesisBelov2017}.

For a stable solution of this problem, we proposed a hybrid approach
that combines an \(L\)-stable fourth-order Rosenbrock method (ROS4)
with a correction procedure based on the works of Goldin and Kalitkin
\citeyearpar{GoldinKalitkin1966}
\citep[see also][]{BelovKalitkin2016, BelovEtAl2017}.
The key feature of the method is that the correction is used not to obtain the solution
but as a step controller.
Its operation signals an unacceptably large integration step, automatically reducing the step.
This allows a high order of accuracy of the basic scheme to be preserved
by effectively preventing the emergence of negative solutions and the jump associated with them.

The problem of ensuring positivity and step control for stiff kinetic systems is an actively studied
one, as reflected, in particular, in works on optimizing built-in step controllers
for the Rosenbrock method
\citep{DregerEtAl2025}.
In contrast to the approach aimed at improving standard controllers,
the presented method offers an alternative solution:
the built-in Goldin--Kalitkin correction procedure acts as a specialized limiting controller,
actively preventing the choice of unacceptably large steps.

We also investigated the hypothesis that numerical noise and instability can be suppressed
by radically reducing the problem dimension--the deactivation of all sparsely populated levels.
Analysis of a singularly perturbed system \citep{LamGoussis1994, LuLaw2008}
showed that blind application of this approach is unacceptable:
time-dependent levels (predominantly with large linear loss rates \(\alpha\))
are encountered among the sparsely populated levels, and their elimination distorts
the dynamics of the entire system.
The time-dependence effect in SN envelopes was also confirmed
\citep{UtrobinChugai2005, PotashovYudin2020, thesisPotashov2020}.
Based on our CSP analysis, we formulated a heuristic rule that allows one to safely deactivate
only those sparsely populated levels that have small \(\alpha\)
(i.e., are slow and weakly affect the overall dynamics).
Such selective deactivation reduces computational costs and rounding errors
in operations with sparse matrices,
but the Goldin--Kalitkin correction remains a direct and guaranteed protection from the jump.

The proposed method is implemented in the \levels code and was used, as an example,
to compute populations in the envelope of the type II-P supernova \sn{2018aoq}
based on the hydrodynamic model constructed by the \stella code
\citep{TsvetkovEtAl2021}.
We demonstrated stable integration of a system of more than 1500 equations
on time scales corresponding to the photospheric phase.
The spectra computed taking into account time-dependent kinetics
reproduce satisfactorily the main features of the observed optical spectra of \sn{2018aoq},
making it possible to refine the hydrodynamic model parameters based on spectroscopic data.

Thus, our main result is the developed and tested computational algorithm
that solves the problem of numerical instability when modeling highly stiff,
time-dependent kinetics in expanding SN envelopes through the hybridization
of the Rosenbrock method with a correction step controller.
The computed spectra show the efficiency of the approach and its applicability
to topical astrophysical problems.


\section*{ACKNOWLEDGMENTS}
I thank A.~V.~Yudin for the useful discussion.

\section*{FUNDING}
This work was supported by RSF grant No.~24-12-00141.

\section*{CONFLICT OF INTEREST}
The author of this work declares that he has no conflicts of interest.

\label{lastpage}

\printbibliography

\end{document}